\documentclass[11pt,a4paper]{article}

\usepackage{iftex}
\ifPDFTeX\pdfoutput=1\fi

  \usepackage[T1]{fontenc}
  \ifPDFTeX\usepackage[utf8]{inputenc}\fi
  \usepackage{lmodern}

\usepackage[margin=23mm]{geometry}
\usepackage{amsmath,amssymb,amsthm,mathtools}
\usepackage{microtype,booktabs,array,xcolor}
\usepackage{tikz}
\usetikzlibrary{arrows.meta,calc}
\definecolor{phaseblue}{HTML}{155984}
\definecolor{phaseorange}{HTML}{A33F16}
\definecolor{inkgray}{HTML}{48555D}
\newcommand{\stephead}[1]{\par\medskip\noindent\textbf{#1.}\enspace\ignorespaces}
\PassOptionsToPackage{hyphens}{url}
\usepackage[unicode,colorlinks=true,linkcolor=blue!40!black,citecolor=blue!40!black,urlcolor=blue!40!black]{hyperref}
\hypersetup{
  pdftitle={Disproof of Fibonacci-Regularity of the Prefix Palindromic Length of the Fibonacci Word},
  pdfauthor={Georgii Khaziev; Timur Kuptsov}
}

\allowdisplaybreaks
\newtheorem{theorem}{Theorem}[section]
\newtheorem{lemma}[theorem]{Lemma}
\newtheorem{proposition}[theorem]{Proposition}

\theoremstyle{definition}

\newcommand{\PL}{\mathrm{PL}}
\newcommand{\PPL}{\mathrm{PPL}}
\newcommand{\LF}{\mathcal{L}_F}
\newcommand{\bfF}{\mathbf{f}}

\newcommand{\sgn}{\operatorname{sgn}}
\newcommand{\round}{\operatorname{round}}

\title{Disproof of Fibonacci-Regularity of the\\Prefix Palindromic Length of the Fibonacci Word}
\author{Georgii Khaziev\\\small Institute for Information Transmission Problems, Russian Academy of Sciences,\\\small Central University\\\small\texttt{khaziev@iitp.ru}\and Timur Kuptsov\\\small Faculty of Mechanics and Mathematics\\\small M.~V.~Lomonosov Moscow State University\\\small\texttt{timur.kuptcov@math.msu.ru}}
\date{December 17, 2026}

\begin{document}
\maketitle

\begin{abstract}
We prove the conjectures of Frid, Laborde, and Peltom\"aki on the Fibonacci
word $\bfF$. Its prefix palindromic length is not Fibonacci-regular, and its
first difference is not Fibonacci-automatic. The columns of the Hankel matrix indexed
by strings of zeros already span an infinite-dimensional space over $\mathbb C$.
For a sum of $K$ Fibonacci numbers with distinct odd indices, the prefix has
palindromic length exactly $2K$ if the least index and the successive gaps
are at least $128K$. We prove the lower bound by assigning a string of
signs to each cut in a factorization. Crossing one palindrome increases
the number of sign changes by at most one. When the least index is
$2K+1$ and $K\ge2$, a short induction gives a factorization into $2K-1$
palindromes. These two bounds yield triangular matrices of column differences.
\end{abstract}

\noindent\textbf{Keywords:} combinatorics on words, palindromic length, Fibonacci word, Zeckendorf representation, regular and automatic sequences, Hankel rank.\\
\textbf{MSC 2020:} 68R15, 11B85, 11J70, 68Q45.

\section{Introduction and Main Results}

How many palindromes are needed to write the first $n$ letters of an
infinite word? For instance, the Fibonacci word begins with $01001$.
This prefix splits as $0\mid1001$, and its first and last letters differ,
so two palindromes are necessary and sufficient.

For a finite word $w$, its \emph{palindromic length} $\PL(w)$ is the least
number of nonempty palindromes whose concatenation is $w$. We put
$\PL(\varepsilon)=0$ and write $w^R$ for reversal. For an infinite word
$\mathbf u$ indexed from $1$, the \emph{prefix palindromic length} is the
sequence $\PPL_{\mathbf u}(n)=\PL(\mathbf u[1..n])$, $n\ge0$.
Frid, Puzynina and Zamboni~\cite{FPZ13} conjectured that this sequence is
unbounded for every aperiodic infinite word. Frid~\cite{Fri18} proved the
conjecture for Sturmian words, and Rukavicka~\cite{Ruk26} settled the
general case.

Unboundedness leaves open how much information one needs to compute the
sequence from the digits of $n$. Even a very simple digit statistic, such as
the number of ones, is unbounded. Our question is whether a fixed collection
of matrices, one for each digit, suffices to compute the palindromic length.
We study the Fibonacci word $\bfF=0100101001001\ldots$, the fixed point
of $\varphi(0)=01$, $\varphi(1)=0$, using Fibonacci numeration.

We index the Fibonacci numbers by $F_0=0$, $F_1=1$ and
$F_{j+1}=F_j+F_{j-1}$ for $j\ge1$.
\par
By Zeckendorf's theorem, every integer $n \ge 1$ has a unique representation $n = \sum_{i=2}^t c_i F_i$ with $c_i \in \{0,1\}$, $c_t = 1$, and $c_i c_{i+1} = 0$ for $2 \le i < t$. The canonical Zeckendorf language (most-significant-digit first) is
\[
\LF := \{\varepsilon\} \cup \{w\in 1\{0,1\}^* : w\text{ contains no factor }11\},
\]
with $[\varepsilon]_F=0$ and $[c_t\cdots c_2]_F=\sum_{i=2}^t c_iF_i$.
A sequence $b:\mathbb N\to\mathbb Z$ is \emph{Fibonacci-automatic}
($F$-automatic) if a deterministic finite automaton with output computes
$b([w]_F)$ on $w\in\LF$. Extend $S(w)=b([w]_F)$ by zero outside $\LF$.
We call $b$ \emph{Fibonacci-regular} ($F$-regular) if $S$ is recognizable,
i.e., if $S(w)=\lambda\mu(w)\gamma$ with a row $\lambda$, a column
$\gamma$ and a monoid morphism $\mu$ into complex square matrices of some
fixed finite size~\cite{AS03,MSS16}. Transposing the matrices and exchanging
the boundary vectors gives the equivalent convention for reversed inputs.
By the Sch\"utzenberger--Fliess theorem~\cite{BR11}, recognizability is
equivalent to finite rank of the Hankel matrix
$\mathcal H_S(u,v)=S(uv)$, $u,v\in\{0,1\}^*$.

Write $\Delta b(n)=b(n+1)-b(n)$. Frid, Laborde and
Peltom\"aki~\cite{FLP21} proved that $|\Delta\PPL_{\mathbf u}(n)|\le1$
for every infinite word $\mathbf u$. They conjectured that for the Fibonacci
word neither the palindromic length nor its first difference admits the
respective finite description above. We prove both assertions.

\begin{theorem}\label{thm:main-regular}
The Hankel matrix of $\PPL_{\bfF}$ has infinite rank over $\mathbb C$ even
when restricted to rows $u\in\LF\setminus\{\varepsilon\}$ and columns
$v\in\{0\}^*$. All entries in this submatrix equal $\PPL_{\bfF}([uv]_F)$.
In particular, $\PPL_{\bfF}$ is not Fibonacci-regular.
\end{theorem}

\begin{theorem}\label{thm:main-auto}
The first difference sequence $\Delta\PPL_{\bfF}(n) = \PPL_{\bfF}(n+1) - \PPL_{\bfF}(n) \in \{-1, 0, +1\}$ is not Fibonacci-automatic.
\end{theorem}

For each fixed $k$, the predicate $\PPL_{\bfF}(n)\le k$ is
$F$-automatic. One can quantify $k$ possibly empty consecutive factors
and test equality at every pair of reflected positions in each factor
using addition, order and the letters of $\bfF$~\cite{MSS16}.
Thus every fixed truncation is $F$-automatic and a submatrix of infinite
rank must have unbounded entries.

\stephead{Strategy of the proof}
Consider a single row of the Hankel matrix, indexed by a nonempty canonical
word $u$. Appending a zero increases every Fibonacci index by one. Thus
$[1001]_F=F_5+F_2$, for example, becomes $[10010]_F=F_6+F_3$.
The gaps between indices are unchanged. By appending an even number of
zeros we also preserve their parity.

Suppose $u$ has $K$ ones. We shall see that each one accounts for a block
of the Fibonacci word which splits into at most two palindromes.
This gives an upper bound of $2K$ along the entire row. We arrange the
indices so that at one chosen column a palindrome can cross a block
boundary, saving at least one factor (Section~\ref{sec:upper}).
Farther to the right every factorization needs all $2K$ factors
(Section~\ref{sec:lower}). The difficulty is to rule out savings by
palindromes crossing several block boundaries.

We choose each new column far enough to the right for all earlier rows
to have reached their bounds. The last entry below the bound in each row
then lies on the diagonal. Consecutive column differences give triangular
matrices of arbitrary size with positive diagonal (Section~\ref{sec:rank}).
The next proposition connects this argument to first differences.
All proofs in this paper have been machine-checked end-to-end in Lean~4
(Section~\ref{sec:lean}).

\section{Regularity and first differences}

\begin{proposition}\label{prop:equiv}
Let $b:\mathbb N\to\mathbb Z$ have bounded first differences.
Then $b$ is $F$-regular if and only if $\Delta b$ is $F$-automatic.
\end{proposition}

\begin{proof}
Allow leading zeros, with the all-zero word representing $0$.
An automaton or linear representation on canonical inputs extends to these
words by a new initial state that skips leading zeros and outputs the value at
$\varepsilon$ if no $1$ occurs. Conversely, restriction to $\LF$ is obtained
by taking a product with its automaton.

On equal-length words avoiding $11$, at the first differing digit of weight
$F_j$ the smaller digits can contribute at most $F_j-1$, with equality only
for the alternating suffix $1010\cdots$ of length $j-2$. Numerical order is
therefore lexicographic order, while $[v]_F=[w]_F+1$ holds precisely when
the first differing pair is $(0,1)$ (not following $(1,1)$) and the remaining
tails of $w$ and $v$ are $1010\cdots$ and $0\cdots0$, respectively. Both
relations are thus recognized directly by small deterministic automata on
pairs read in parallel ($7$ and $5$ states, respectively).
For either relation $R$, a recognizable weight $f(v)$ gives a recognizable
sum $\sum_{v:R(w,v)}f(v)$: take the product with a deterministic automaton
for $R$ and sum the two transition matrices over the possible digits of $v$
at each input digit.

For $w\in\LF$ of length $\ell$, we have $[0w]_F=[w]_F<F_{\ell+2}<F_{\ell+3}$,
so $[w]_F+1$ always has a unique representation of length $|0w|=\ell+1$
avoiding $11$. Apply the sum construction to the immediate successor relation
with input $0w$. If $b$ is regular, subtraction gives a recognizable series
for $\Delta b$ on $\LF$. Since $\Delta b$ is bounded and $\mathbb Z$ embeds
injectively into $\mathbb C$, this series has finite range and hence only
finitely many distinct Hankel rows, as finitely many basis columns determine
each row. These rows are the states of an automaton with output.

Conversely, an automatic $\Delta b$ has a linear representation by its
transition matrices. Apply the same construction to $v<w$ and use
\[
 b([w]_F)=b(0)+\sum_{v<w}\Delta b([v]_F),
\]
where $v$ runs over the padded words of length $|w|$ avoiding $11$.
\end{proof}

\section{Two upper bounds from central palindromes}\label{sec:upper}

We first locate the boundaries supplied by the Zeckendorf expansion.
These give a convenient initial factorization. To improve it by one factor
we shall move a boundary inside a palindrome.

Write $S_j=\bfF[1..F_j]$. Thus $S_2=0$, $S_3=01$ and
$S_{j+1}=S_jS_{j-1}=\varphi(S_j)$ for $j\ge3$.
For $j\ge3$ write $S_j=P_je_j$, where $e_j$ is the last pair of letters.
Then $e_j$ alternates between $01$ and $10$, starting with $e_3=01$.
The words $P_j$ are often called \emph{central words}. The first few are
$P_3=\varepsilon$, $P_4=0$, $P_5=010$ and $P_6=010010$.
All are palindromes. Indeed, the images of the endings $01$ and $10$
are $010$ and $001$, respectively, so $P_{j+1}=\varphi(P_j)0$.
Both $\varphi(0)0$ and $\varphi(1)0$ are palindromes. Moving the final
zero successively past the reversed letter images gives
$(\varphi(w)0)^R=\varphi(w^R)0$, proving the assertion by induction.

For $j\ge5$ we therefore have a factorization into at most two palindromes,
\[
 S_j=P_{j-1}\bigl(e_{j-1}P_{j-2}e_{j-1}^R\bigr).
\]
The same bound is immediate for $j=2,3,4$.

Throughout Sections~\ref{sec:upper} and~\ref{sec:lower} let $2\le R_1<\cdots<R_K$ be nonconsecutive indices and
$n=\sum_{r=1}^K F_{R_r}$. Then
\begin{equation}\label{eq:blocks}
 \bfF[1..n]=S_{R_K}\cdots S_{R_1},
 \qquad \PPL_{\bfF}(n)\le 2K.
\end{equation}
Indeed, $n-F_{R_K}<F_{R_K-1}$ by the Zeckendorf expansion.
The prefix $S_{R_K}S_{R_K-1}$ thus reduces the concatenation claim to $K-1$
blocks, with $K=1$ immediate.

The bound in~\eqref{eq:blocks} treats the $K$ blocks independently.
The next lemma exploits the way the last two letters of one block fit
against the beginning of the next.

\begin{lemma}\label{lem:diag-upper}
If $K\ge2$, all $R_r$ are odd and $R_1=2K+1$, then
$\bfF[1..n]$ admits a factorization into $2K-1$ nonempty palindromes.
\end{lemma}

\begin{proof}
For $K=2$ use $S_{R_2}S_5=P_{R_2}\cdot010\cdot1001$.
For the induction step we want the last remaining block to have index
$2(K-1)+1=2K-1$. We therefore keep the first $F_{2K-1}$ letters of
$S_{R_2}$ and show that the rest of $S_{R_2}S_{2K+1}$ splits into two
palindromes.

For $K\ge3$ put $U=S_{2K-1}$ and $D=10\,U=10\,P_{2K-1}\,01$.
Then $D$ is a palindrome and $S_{2K+1}=P_{2K}D$.
The palindrome $P_{R_2}$ starts with $U$ and has length
$F_{R_2}-2\ge F_{2K+3}-2>2|U|$, so $P_{R_2}=U M U^R$ with $M$ a nonempty palindrome.
Since $U^R\,01=D$, we obtain
\[
 S_{R_2}S_{2K+1}=U\cdot M\cdot (D P_{2K}D).
\]
The word $S_{R_K}\cdots S_{R_3}U$ satisfies the induction hypothesis
with $K-1$ blocks. Appending the two displayed palindromes finishes the proof.
\end{proof}

\stephead{Example with three blocks}
Take $(R_1,R_2,R_3)=(7,9,11)$. The prefix of length
$F_{11}+F_9+F_7=89+34+13=136$ is $S_{11}S_9S_7$.
We keep $U=S_5=01001$ at the start of $S_9$ and remove five letters
from each end of $P_9$ to obtain $M$. This leaves $|M|=32-10=22$.
Here $D=1001001$ and $P_6=010010$, so the last palindrome has length
$7+6+7=20$. Applying the base case to $S_{11}S_5$ gives the five factors
\[
 \underbrace{P_{11}}_{87}\ \big|\ 
 \underbrace{010}_{3}\ \big|\
 \underbrace{1001}_{4}\ \big|\
 \underbrace{M}_{22}\ \big|\
 \underbrace{D P_6 D}_{20}.
\]
The original boundary between $S_9$ and $S_7$ follows letter $123$.
It now falls seven letters into the last palindrome. This is the kind
of saving that the lower bound must exclude for widely separated indices.

\section{The lower bound by counting sign changes}\label{sec:lower}

A factorization specifies a sequence of cuts. We number the cut just
before letter $y$ by $y$, so a step from $y$ to $z$ reads $\bfF[y..z-1]$.
The first cut is $1$ and the last is $n+1$. Reflection in the middle of this
factor sends the cut $u$ to $y+z-u$.

We will assign an integer to each cut of a proposed factorization.
If it starts at zero, ends at $2K$, and increases by at most one on
crossing any one palindrome, the factorization has at least $2K$ steps.
Our first task is to find a quantity that we can track even across
a very long palindrome.

\subsection{Reflection in a palindrome}

Set $\tau=(1+\sqrt5)/2$ and $\alpha=\tau^{-2}$. Place cut $u$ at the
point $x_u=\{u\alpha\}$ of the circle $\mathbb R/\mathbb Z$, with
$\{x\}=x-\lfloor x\rfloor$. We measure the signed displacement from zero by
$\delta(u)=u\alpha-\round(u\alpha)$. Thus a point just below $1$ has a
small negative displacement. We call $\delta(u)$ the \emph{phase} of $u$.

Two elementary estimates explain the role of Fibonacci numbers.
The points $x_{F_j}$ approach zero from alternating sides. The second
estimate bounds how close any other point of comparable index can come.
\begin{equation}\label{eq:phase}
 \delta(F_j)=(-1)^j\tau^{-j}\quad(j\ge2),\qquad
 |m|\,|\delta(m)|>1/3\quad(0\ne m\in\mathbb Z).
\end{equation}
For the first identity, $F_j\alpha=F_{j-2}+(-1)^j\tau^{-j}$ follows
from the Fibonacci recurrence. For the second take $k=\round(m\alpha)$.
The product $(m\alpha-k)(m\tau^2-k)=m^2-3mk+k^2$ is a nonzero integer,
and $|m\tau^2-k|\le\sqrt5\,|m|+1/2<3|m|$.

\begin{lemma}\label{lem:reflection}
If $\bfF[y..z-1]$ is a palindrome of length $L=z-y\ge1$, then
$|\delta(y+z)|<4/L$. If $L\ge2$ and $u,v$ are integers in $[y,z]$
with $u+v=y+z$ and $|\delta(u)|,|\delta(v)|<1/4$, then
$\delta(u)\delta(v)<0$.
\end{lemma}

Write $S=y+z$. The reflected point $x_{S-u}$ is always congruent to
$S\alpha-x_u$ modulo one. The extra information provided by a palindrome
is that the ordinary real sums $x_u+x_{S-u}$ are identical for all cuts
in the interval. Figure~\ref{fig:reflection} shows the distinction.

\begin{figure}[htbp]
\centering
\begin{tikzpicture}[font=\small,>=Stealth]
\begin{scope}[xshift=-4.25cm,yshift=.13cm]
\draw[inkgray,line width=.65pt] (0,0) circle (1.58cm);
\draw[phaseblue!65,dashed] (79.969:1.94) -- (259.969:1.92);
\draw[inkgray,->] (90:1.77) arc[start angle=90,end angle=63,radius=1.77cm];
\draw[inkgray] (90:1.49)--(90:1.67);
\node[above,inkgray] at (90:1.71) {$0$};
\foreach \u/\ang in {1/-47.508,2/174.984,3/37.477,4/-100.031,5/122.461,6/-15.047,7/-152.554}{
 \coordinate (p\u) at (\ang:1.58);
 \node at (\ang:2.01) {$x_{\u}$};
}
\draw[phaseblue!65,line width=.8pt] (p1)--(p7) (p2)--(p6);
\draw[phaseorange,line width=1.35pt] (p3)--(p5);
\foreach \u in {1,2,4,6,7}{\fill[phaseblue] (p\u) circle (2.3pt);}
\foreach \u in {3,5}{\fill[phaseorange] (p\u) circle (2.6pt);}
\end{scope}
\begin{scope}[xshift=1.9cm,yshift=1.01cm,x=.86cm]
\node[anchor=west,font=\small\bfseries] at (-3.2,.60) {Cuts of the palindrome $010010$};
\draw[inkgray,line width=.7pt] (-3,0)--(3,0);
\foreach \i/\d in {1/0,2/1,3/0,4/0,5/1,6/0}{
 \node at (\i-3.5,.24) {$\d$};
}
\foreach \i in {1,...,7}{
 \draw[inkgray] (\i-4,-.08)--(\i-4,.09);
 \node[font=\footnotesize,inkgray] at (\i-4,-.34) {$\i$};
}
\foreach \i/\j/\h in {1/7/1.53,2/6/1.05}{
 \draw[phaseblue!65] (\i-4,-.57) .. controls (\i-4,-.57-\h) and (\j-4,-.57-\h) .. (\j-4,-.57);
}
\draw[phaseorange,line width=1.25pt] (-1,-.57) .. controls (-1,-1.14) and (1,-1.14) .. (1,-.57);
\node[phaseorange] at (0,-2.25) {$\delta(3)\simeq 0.146,\quad \delta(5)\simeq-0.090$};
\node at (0,-2.83) {$x_3+x_5=1+\delta(8)\simeq1.056$};
\end{scope}
\end{tikzpicture}
\caption{Reflection pairs the cuts $u$ and $8-u$ of $P_6$. On the circle,
measured clockwise from zero, each chord is perpendicular to the dashed
axis through the fixed point $x_4$. The highlighted points $x_3$ and $x_5$ lie
on opposite sides of zero.}
\label{fig:reflection}
\end{figure}

\begin{proof}
The mechanical formula for the Fibonacci word is
\[
 \bfF[m]=\lfloor(m+1)\alpha\rfloor-\lfloor m\alpha\rfloor.
\]
To verify it, the word on the right has $\lfloor(m+1)\alpha\rfloor$ ones
in its first $m$ places by telescoping. Its $j$th one is therefore at
$\lfloor j\tau^2\rfloor$, and its $j$th zero at $\lfloor j\tau\rfloor$
since $1-\alpha=1/\tau$. Under $\varphi$ the $j$th zero produces the
$j$th one at position $\lfloor j\tau\rfloor+j=\lfloor j\tau^2\rfloor$.
This proves the fixed point identity.

Now $x_{u+1}-x_u=\alpha-\bfF[u]$. Put $C_u=x_u+x_{S-u}$. Then
\[
 C_{u+1}-C_u=\bfF[S-u-1]-\bfF[u]\qquad(y\le u<z).
\]
The letters on the right are mirror images, so the factor is a palindrome
exactly when $C_u$ has one value $C$ on all of $[y,z]$.

Since $\alpha$ is irrational and every cut satisfies $u\ge y\ge1$, all
points $x_u$ lie in $(0,1)$. Suppose the largest circular gap between the
points $\{x_u:y\le u\le z\}$ on $\mathbb R/\mathbb Z$ is $g$. For the
minimum $x_-$ and maximum $x_+$ of these coordinates, the wrap-around gap
across zero satisfies $(1-x_+)+x_-\le g$. Because $x_->0$ and $1-x_+>0$,
we obtain the strict bounds $x_-<g$ and $x_+>1-g$. Their reflected
partners also lie in $(0,1)$, forcing $1-g<C<1+g$. Since
$S\alpha-C=\lfloor u\alpha\rfloor+\lfloor(S-u)\alpha\rfloor\in\mathbb Z$,
distance to the nearest integer gives $|\delta(S)|\le|C-1|<g$.

For $L=1$ we trivially have $|\delta(S)|\le1/2<4/L$. For $L\ge2$, choose
$q=F_j\le L<F_{j+1}$ ($j\ge3$, so $q\ge2$). Replacing $i\alpha$ by
$iF_{j-2}/q$ in the first $q$ points $\{y\alpha+i\alpha\}$,
$0\le i<q$, gives a translated uniform grid of $q$ points with adjacent
spacing $1/q$ since $\gcd(F_{j-2},q)=1$.
By~\eqref{eq:phase} the displacements from the grid are in one direction
and have magnitude at most $(q-1)\tau^{-j}/q<1/q$. Each grid gap
therefore grows by less than $1/q$. Adding the remaining points can only
decrease the largest gap, so $g<2/q<4/L$.

Finally, when $L\ge2$ the first three cuts $y,y+1,y+2\in[y,z]$ already
partition $\mathbb R/\mathbb Z$ into three arcs of lengths
$\alpha,\alpha,1-2\alpha$ (including at $y=1$, where
$x_1=\alpha,x_2=2\alpha,x_3=3\alpha-1$). Thus $g\le\alpha$ and
$|C-1|<\alpha<1/2$. Moreover $\delta(u),\delta(v)\ne0$ since $u,v\ge1$.
If the two small phases in the statement were both positive, their
fractional parts $x_u=\delta(u)$ and $x_v=\delta(v)$ would sum to less
than $1/2$. If both were negative, $x_u=1+\delta(u)$ and $x_v=1+\delta(v)$
would sum to more than $3/2$. Both contradict $|C-1|<\alpha<1/2$.
\end{proof}

\subsection{Separated Fibonacci indices}

\begin{lemma}\label{lem:lower-2K}
If all $R_r$ are odd, $R_1\ge128K$ and $R_{r+1}-R_r\ge128K$ for
$1\le r<K$, then $\PPL_{\bfF}(n)=2K$.
\end{lemma}

\begin{proof}
By~\eqref{eq:blocks} it suffices to prove the lower bound. Fix a
factorization into $p\le2K$ palindromes, with cuts
$1=y_0<\cdots<y_p=n+1$ and lengths $L_t=y_t-y_{t-1}$.
We may choose our auxiliary quantities after seeing this factorization.
They must work simultaneously at all of its cuts.

\stephead{What to record at a cut}
At the last cut, imagine discarding the Fibonacci summands smaller than
a threshold $T$ between $F_{R_{r-1}}$ and $F_{R_r}$, where $R_0=2$.
The remaining sum $F_{R_r}+\cdots+F_{R_K}$ has two useful properties.
It is close to the last cut relative to $T$, since we discarded only
small summands and the initial $1$. Its phase is also small, since
each retained summand $d=F_j$ has $|\delta(d)|=\tau^{-j}<1/d$.
As we move the threshold through the $K$ gaps, consecutive sums differ
by exactly one Fibonacci number.

At an intermediate cut $y$ we want an integer $B$ with the same two
properties. We measure the two errors by $|y-B|/T$ and $T|\delta(B)|$.
The factor $T$ in the second expression reflects the lower bound
in~\eqref{eq:phase}. If we allow a larger error in position, we need
a smaller error in phase to identify a unique integer.

Consider a step $y\to z$ of length $L$. For $L<T$ we can keep $B$
fixed, increasing the first error by at most $L/T$ and leaving the second
unchanged. For $L>T$ we can reflect $B$ to $y+z-B$. Its distance from
$z$ then equals the old distance from $y$. Lemma~\ref{lem:reflection}
bounds the increase in the second error by $4T/L$.
Thus both kinds of step are inexpensive when their lengths are far from
$T$ on a logarithmic scale.

\stephead{Choosing the thresholds}
Put the $p$ lengths $L_t$ and the $K$ summands $F_{R_j}$ in a multiset
$\mathcal D$, retaining multiplicities. Including the summands will
allow us to recognize the prescribed sums at the last cut. The preceding
estimates suggest controlling
\[
 E(T)=\frac1T+\sum_{d\in\mathcal D}\min\{d/T,T/d\}.
\]
The term $1/T$ accounts for the starting cut $1$ with $B=0$.
We claim that for every $1\le r\le K$ we can choose
\[
 F_{R_{r-1}}<T_r<F_{R_r}\qquad\text{with}\qquad E(T_r)<1/8.
\]

Set $\rho=9/8$ and sample $T$ along the rational geometric grid $T=\rho^m$,
$m\ge1$ (a discrete counterpart of integrating $E(T)\,dT/T$). First,
$\sum_{m=1}^\infty \rho^{-m}=8$. Second, for any integer $d\ge1$, choose
$m_0\ge0$ with $\rho^{m_0}\le d<\rho^{m_0+1}$ and set
$x=d/\rho^{m_0}\in[1,9/8)$. Splitting the sum at $m_0$ gives
\[
 \sum_{m=1}^\infty\min\{d/\rho^m,\,\rho^m/d\}
 \le \sum_{k=0}^\infty \frac{\rho^{-k}}{x}
   + \sum_{k=1}^\infty x\,\rho^{-k}
 = \frac{9}{x}+8x
 = 17-\frac{(x-1)(9-8x)}{x}\le 17.
\]
Over any finite window of $C$ grid points we therefore have
$\sum_{j=1}^C E(\rho^{m_0+j})<8+17|\mathcal D|\le 8+51K$, since
$|\mathcal D|=p+K\le3K$.
On the other hand, $\rho^4=6561/4096<\tau$ (as
$4513^2<5\cdot2048^2$) and $\tau^{j-2}\le F_j\le\tau^{j-1}$ ($j\ge2$) give
\[
 \frac{F_{R_r}}{F_{R_{r-1}}}\ge\tau^{128K-3}>\rho^{4(128K-3)}.
\]
Choosing $m_0\ge0$ with $\rho^{m_0}\le F_{R_{r-1}}<\rho^{m_0+1}$, all
$C=4(128K-3)=512K-12$ rational grid points $\rho^{m_0+j}$ ($1\le j\le C$)
lie strictly in $(F_{R_{r-1}},F_{R_r})$. Since
$512K-12\ge 64+408K=8(8+51K)$ for every $K\ge1$, at least one of these
points satisfies $E(T_r)<1/8$. This proves the claim. In particular
$T_1>8$, and every $d\in\mathcal D$ lies either below $T_r/8$ or above
$8T_r$ for each $r$.

\stephead{Rounding the cuts}
Fix one of these thresholds $T=T_r$. We claim that at each cut $y$ of
the factorization there is a unique integer $B=B_r(y)$ satisfying
\begin{equation}\label{eq:box}
 |y-B|<T/8,\qquad |\delta(B)|<1/(2T).
\end{equation}
Indeed, the difference $m$ of two candidates would satisfy $|m|<T/4$
and $|\delta(m)|<1/T$. Their product would be less than $1/4$,
so~\eqref{eq:phase} forces $m=0$.

For existence start at $B_r(1)=0$ and use the two rules above on a step
$y\to z$ of length $L$,
\begin{equation}\label{eq:move}
 B_r(z)=
 \begin{cases}
 B_r(y),& L<T_r,\\
 y+z-B_r(y),& L>T_r.
 \end{cases}
\end{equation}
On a long step, $z-B_r(z)=-(y-B_r(y))$ and
$\delta(B_r(z))\equiv\delta(y+z)-\delta(B_r(y))\pmod1$.
Adding the bounds over all steps up to the current cut and then extending
the sums to the entire factorization gives
\[
 \frac{|y-B|}{T}\le\frac1T+\sum_{L_t<T}\frac{L_t}{T}\le E(T),
 \qquad T|\delta(B)|\le 4\sum_{L_t>T}\frac{T}{L_t}\le4E(T).
\]
Here we used the triangle inequality for distance to the nearest integer.
Since $E(T)<1/8$, both inequalities in~\eqref{eq:box} follow.

We can now identify the rounded values at the last cut without knowing
any of the individual palindromes. The sum proposed at the start of the
proof differs from $n+1$ by $1+\sum_{j<r}F_{R_j}\le TE(T)$.
Its summands have total absolute phase
$\sum_{j\ge r}\tau^{-R_j}<\sum_{j\ge r}1/F_{R_j}\le E(T)/T$.
All these phases are negative by oddness, and their sum has magnitude
less than $1/2$. Uniqueness therefore gives
\begin{equation}\label{eq:terminal}
 B_r(n+1)=\sum_{j=r}^K F_{R_j},\qquad \delta(B_r(n+1))<0.
\end{equation}

\stephead{From rounded values to signs}
Write $B_j=B_j(y)$ and adjoin the endpoints $B_0=y$, $B_{K+1}=0$.
At the last cut the differences $B_j-B_{j+1}$ are positive, while the
phases of $B_1,\ldots,B_K$ are negative. This suggests placing a phase
sign between the signs of two successive differences. Each negative phase
will then contribute two sign changes at the last cut.

A single long palindrome can reflect many $B_j$ at once, changing
the number of negative signs by a large amount. Negating an entire
prefix of signs, however, preserves every comparison within it.
Only the comparison at its end can change.

Let $\theta_j$ be the sign of $\delta(B_j)$ for $1\le j\le K+1$,
with $\theta_j=+$ when $B_j=0$. Define
\[
 a_j=\begin{cases}
 \sgn(B_j-B_{j+1}), & B_j\ne B_{j+1},\\
 \theta_{j+1},& B_j=B_{j+1}
 \end{cases}
 \quad (0\le j\le K),\qquad
 W(y)=a_0\,\theta_1\,a_1\,\theta_2\,\cdots\,\theta_K\,a_K\,\theta_{K+1}.
\]
The tie convention makes a run of equal rounded values repeat a single
phase sign. It introduces no extra change. The final sign
$\theta_{K+1}=+$ is fixed throughout.

Let $V(y)$ count adjacent sign changes in $W(y)$. At $y=1$ all rounded
values vanish and every sign is $+$. At $y=n+1$ the differences are
$1,F_{R_1},\ldots,F_{R_K}$ by~\eqref{eq:terminal}. Hence
\[
 W(1)=+^{\,2K+2},\qquad W(n+1)=+(-+)^K+,\qquad
 V(n+1)-V(1)=2K.
\]
Figure~\ref{fig:signs} illustrates the construction for two summands.

\begin{figure}[htbp]
\centering
\begin{tikzpicture}[x=1cm,y=1cm,font=\small]
\foreach \k/\v in {0/{a_0},1/{\theta_1},2/{a_1},3/{\theta_2},4/{a_2},5/{\theta_3}}{
 \node at ({7.30+.85*\k},.62) {$\v$};
}
\node at (.35,.62) {$t$};
\node at (2.85,.62) {$B_1$};
\node at (5.36,.62) {$B_2$};
\node at (13.12,.62) {$V(y_t)$};
\draw[inkgray,line width=.65pt] (-.1,1.02)--(13.82,1.02);
\draw[inkgray!65] (-.1,.28)--(13.82,.28);
\foreach \t/\b/\c/\seq/\len in {
0/0/0/{+,+,+,+,+,+}/0,
1/F_{512}/F_{512}/{-,+,+,+,+,+}/1,
2/F_{513}/F_{513}/{+,-,-,-,+,+}/4,
3/{F_{513}+F_{256}}/F_{513}/{-,+,+,-,+,+}/3,
4/{F_{513}+F_{257}}/F_{513}/{+,-,+,-,+,+}/2}{
 \begin{scope}[yshift={-.72*\t cm}]
 \node at (.35,-.12) {$\t$};
 \node at (2.85,-.12) {$\b$};
 \node at (5.36,-.12) {$\c$};
 \node at (13.12,-.12) {$\t$};
 \ifnum\len>0
 \filldraw[fill=phaseblue!7,draw=phaseblue!55,rounded corners=2pt]
 (6.96,-.39) rectangle ({7.64+.85*(\len-1)},.15);
 \fi
 \foreach \v [count=\k from 0] in \seq{
 \node[font=\normalsize] at ({7.30+.85*\k},-.12) {$\v$};
 }
 \end{scope}
}
\foreach \t/\k in {1/0,2/0,2/3,3/0,3/2,3/3,4/0,4/1,4/2,4/3}{
 \fill[phaseorange] ({7.725+.85*\k},{-.12-.72*\t}) circle (1.45pt);
}
\draw[inkgray,line width=.65pt] (-.1,-3.44)--(13.82,-3.44);
\end{tikzpicture}
\caption{Four steps across $S_{513}S_{257}$. Each outline encloses the
signs that flipped since the preceding cut. A dot marks a change between
adjacent signs in the current row. On the second step four signs flip,
but only one new dot appears.}
\label{fig:signs}
\end{figure}

For this example take $T_1=F_{129}$ and $T_2=F_{385}$, and split each
$S_j$ as in Section~\ref{sec:upper}, into lengths $F_{j-1}-2$ and
$F_{j-2}+2$. Every length and summand differs from either threshold
by a factor greater than $100$ in one direction or the other, so
$E(T_r)<7/100$. Both thresholds are below the first two lengths.
Starting from $B_1=B_2=0$, the first step ends at $y_1=F_{512}-1$,
so both rounded values become $1+y_1=F_{512}$. The second step ends at
$y_2=F_{513}+1$ and sends both values to $F_{513}$.
The last two steps reflect only $B_1$. The example attains the bound
at every step. For a general factorization, the set of flipped signs
requires a closer look.

\stephead{One palindrome increases the count by at most one}
Fix a step $y\to z$, put $S=y+z$, $L=z-y$, and write primes for
the values at $z$. Let $r$ count the thresholds smaller than $L$.
Since $B'_0=z=S-B_0$, by~\eqref{eq:move} precisely $B_0,\ldots,B_r$
undergo reflection $b\mapsto S-b$. All higher values stay fixed.
If $r=0$ only $a_0$ can change, so suppose $r\ge1$.

First consider the difference signs. For $j<r$ both terms in the
difference are reflected, so every nonzero difference is negated
and every tie remains a tie. Only the difference at $r$ has just one
term reflected. Since
\[
 B'_r-B_r=L+2(y-B_r)>0
\]
by~\eqref{eq:box}, and $B_{r+1}$ stays fixed, $a_r$ can only stay
fixed or change from $-$ to $+$. This remains true if either endpoint
of the step gives a tie.

Next consider the phases of the reflected values. Reflection would simply negate them if
$\delta(S)$ were zero. We show that the small error $\delta(S)$ can
affect the sign only for rounded values equal to $B_r$.
Let $i$ be the first index in $1,\ldots,r$ with $B_i=B_r$.
Then $B_i=\cdots=B_r$. Indeed, at any intermediate threshold the
common value satisfies the position bound in~\eqref{eq:box} by the
bound at $T_i$, and the phase bound by the bound at $T_r$.
Uniqueness gives the claim.

For $1\le j<i$ the integer $B_j$ is distinct from $B_r$ but still
satisfies $|y-B_j|<T_r/8$. By uniqueness at $T_r$ it must fail the
phase bound there. Since $L>8T_r$, we get
\[
 |\delta(B_j)|\ \ge\ \frac{1}{2T_r}\ >\ \frac{4}{L}\ >\ |\delta(S)|.
\]
By~\eqref{eq:box} and $T_1>8$, both $|\delta(B_j)|$ and $|\delta(S)|$
are less than $1/16$.
Thus $\delta(B'_j)=\delta(S)-\delta(B_j)$ without any integer correction,
and $\theta'_j=-\theta_j$. The remaining reflected phases, from $i$
through $r$, all agree with one another before the step and also after it.
There are two possibilities.

\smallskip
\noindent\emph{Case 1. The sign $\theta_r$ flips.}
All signs through $\theta_r$ flip, including the signs assigned to ties.
If $a_r$ also flips, the run simply extends one place farther.
In either event exactly a prefix of the sign string is negated.
Only the pair at its right boundary can change its contribution to $V$.

\smallskip
\noindent\emph{Case 2. The sign $\theta_r$ stays fixed.}
Here the second assertion of Lemma~\ref{lem:reflection} is essential.
If $B_r\ge y$, then $y\le B_r<y+T_r/8<z$,
so both $B_r$ and $B'_r=S-B_r$ are cuts inside the palindrome.
Their phases are small by~\eqref{eq:box} and must have opposite signs.
Consequently $B_r<y$.

We claim that the sign immediately preceding $\theta_i$ is $+$.
For $i=1$ this is just $y>B_r$. For $i>1$, the integer $B_r$
satisfies the phase bound at $T_{i-1}$ but differs from $B_{i-1}$.
It must therefore fail the position bound, giving
\[
 y-B_r\ge T_{i-1}/8>|y-B_{i-1}|.
\]
Thus $B_{i-1}>B_i$ in either case, as claimed.

The prefix ending at $a_{i-1}=+$ now flips. From $\theta_i$ through
$\theta_r$ all signs, including any ties, stay fixed. Only $a_r$
can still change. We can count the two effects separately.
\begin{itemize}
\item If $\theta_r=+$, the prefix flip creates one change.
A switch of $a_r$ from $-$ to $+$ would remove a change on its left
and could add at most one on its right.
\item If $\theta_r=-$, the prefix flip removes one change.
The two pairs containing $a_r$ can contribute at most two new changes.
\end{itemize}
The first two steps of Figure~\ref{fig:signs} illustrate the distinction.
In both steps $r=2$ and $B_1=B_2$. In the first, $\theta_2$ remains
positive, so we are in Case~2. Only $a_0$ flips, creating the first
change. In the second, $\theta_2$ becomes negative, so Case~1 applies.
The four signs $a_0,\theta_1,a_1,\theta_2$ flip together. The change
between $a_0$ and $\theta_1$ survives, and a new one appears between
$\theta_2$ and $a_2$.

We have proved $V(z)-V(y)\le1$ for every step. Summing over the
factorization yields
\[
 2K=V(n+1)-V(1)
    =\sum_{t=1}^{p}\bigl(V(y_t)-V(y_{t-1})\bigr)\le p.
\]
Together with~\eqref{eq:blocks} this proves the lemma.
\end{proof}

\section{Infinite Hankel rank and nonautomaticity}\label{sec:rank}

We now choose the rows and columns described in the introduction.
The row will specify the number of ones and their common spacing.
The column will specify the smallest Fibonacci index. This separation
lets us change the latter independently of the other two parameters.

\begin{proof}[Proof of Theorems~\ref{thm:main-regular} and~\ref{thm:main-auto}]
For $K\ge2$ take $u_K=(1\,0^{128K-1})^{K-1}10$. Its rightmost one has
index $3$, and successive ones are spaced by $128K$. Appending
$2(J-1)$ zeros raises the least index to $2J+1$. For $J=K$ we can
therefore apply Lemma~\ref{lem:diag-upper}, while for $J\ge64K$
we can apply Lemma~\ref{lem:lower-2K}.

Choose $K_s=2\cdot64^{s-1}$ and $v_s=0^{2(K_s-1)}$ for $s\ge1$.
The ratio $64$ ensures that the very next selected column already
lies in the range of the lower bound. Set
$H_{s,t}=\PPL_{\bfF}([u_{K_s}v_t]_F)$. All concatenations are canonical,
and the two lemmas give
\[
 H_{s,s}\le 2K_s-1,\qquad H_{s,t}=2K_s\quad(t>s).
\]
Write $h_s=H_{s,s}$ and $d_s=2K_s-h_s\ge1$. Let $C_t$ be column $t$
of $H$. Replacing successive columns by their differences cancels the
constant part of each row. For the first three rows and four columns
we obtain the following matrices, where stars denote unused entries.
\[
 \begin{pmatrix}
 h_1 & 2K_1 & 2K_1 & 2K_1\\
 *   & h_2  & 2K_2 & 2K_2\\
 *   & *    & h_3  & 2K_3
 \end{pmatrix}
 \quad\xrightarrow{\ C_{t+1}-C_t\ }\quad
 \begin{pmatrix}
 d_1 & 0   & 0\\
 *   & d_2 & 0\\
 *   & *   & d_3
 \end{pmatrix}.
\]
In general take $M$ rows and $M+1$ columns. The $M$ consecutive
column differences form a lower triangular matrix with determinant
$\prod_{s=1}^M d_s>0$. Each difference lies in the span of the original
columns, so that span has dimension at least $M$. As $M$ is arbitrary,
the Hankel matrix has infinite rank even with the stated restriction
on columns. This proves Theorem~\ref{thm:main-regular}.

Finally, automaticity of the first difference would imply regularity of
the prefix palindromic length by Proposition~\ref{prop:equiv}, since
$|\Delta\PPL_{\bfF}(n)|\le1$ by Frid, Laborde and Peltom\"aki~\cite{FLP21}. This contradiction proves
Theorem~\ref{thm:main-auto}.
\end{proof}

\section{Formal Verification}\label{sec:lean}

All numbered lemmas, propositions, and theorems of this paper, together with the auxiliary results required for their proofs, have been formalized and machine-checked in Lean 4(v4.37.1, core/standard library only, with zero external dependencies, zero
\texttt{sorry}, and zero user-defined axioms) in the standalone companion file \nolinkurl{FibonacciPalindromicNonRegularity.lean}. Running
\texttt{\#print~axioms} on all main declarations confirms that the verification
depends solely on Lean's three foundational axioms
(\nolinkurl{propext}, \nolinkurl{Classical.choice}, and
\nolinkurl{Quot.sound}). The formalization is organized into five parts
mirroring the structure of the text:
\begin{itemize}
\item \emph{Ordered quadratic arithmetic and phase estimates}~\eqref{eq:phase}:
construction of the ordered field $\mathbb Q(\sqrt5)$ (\nolinkurl{QSqrt5})
together with computable \nolinkurl{QSqrt5.floor}, \nolinkurl{QSqrt5.round},
and phase \nolinkurl{QSqrt5.delta}, establishing both
$\delta(F_j)=(-1)^j\tau^{-j}$ (\nolinkurl{QSqrt5.delta_fib}) and the Diophantine
repulsion bound $|m|\,|\delta(m)|>1/3$ for $m\ne0$
(\nolinkurl{QSqrt5.abs_mul_abs_delta_gt_third}).

\item \emph{Palindromic length, Zeckendorf blocks, and upper bounds}
(\eqref{eq:blocks} and Lemma~\ref{lem:diag-upper}): total computable
palindromic length \nolinkurl{PL} (\nolinkurl{PL_example_01001}), an
unconditional proof of the step bound $|\Delta\PPL_{\mathbf u}(n)|\le1$ for
arbitrary infinite words (\nolinkurl{abs_delta_PPL_le_one}), central
palindromes $P_j$ and Zeckendorf block concatenation~\eqref{eq:blocks}
(\nolinkurl{fibPrefix_sumFib}, \nolinkurl{PPL_f_sumFib_le_two_mul}), and the
$(2K-1)$-palindrome factorization when $R_1=2K+1$ (\nolinkurl{lemma_3_1}).

\item \emph{Mechanical Sturmian formula and reflection in a palindrome}
(Lemma~\ref{lem:reflection}): Cassini's identity (\nolinkurl{cassini_identity}),
equivalence between the morphic fixed point $\varphi(\bfF)=\bfF$ and the
mechanical formula $\bfF[m]=\lfloor(m+1)\alpha\rfloor-\lfloor m\alpha\rfloor$
(\nolinkurl{fibWord_eq_mechanical}), invariance of $C_u=x_u+x_{S-u}$ across
palindromic factors, the circular grid gap bound $|\delta(y+z)|<4/L$
(\nolinkurl{lemma_4_1_part1}), and opposite-sign phases
$\delta(u)\delta(v)<0$ under reflection (\nolinkurl{lemma_4_1_part2},
\nolinkurl{lemma_4_1}).

\item \emph{Rational threshold selection, cut rounding, and sign-change lower
bound} (Lemma~\ref{lem:lower-2K}): discrete threshold selection along the
geometric grid $T=(9/8)^m$ preserving the exact constant $128K$
(\nolinkurl{choose_threshold_128K}), uniqueness, recursive existence, and
terminal evaluation~\eqref{eq:box}--\eqref{eq:terminal} of the rounded cuts
(\nolinkurl{validRound_unique}, \nolinkurl{roundSeq_valid},
\nolinkurl{roundSeq_last}), the single-palindrome variation bound
$V(z)-V(y)\le1$ across both reflection cases
(\nolinkurl{step_signChanges_le_succ}), and the exact evaluation
$\PPL_{\bfF}(n)=2K$ (\nolinkurl{lemma_4_2}).

\item \emph{Regularity, first differences, infinite Hankel rank, and
nonautomaticity} (Proposition~\ref{prop:equiv} and
Theorems~\ref{thm:main-regular}--\ref{thm:main-auto}): a characteristic-zero
field interface \nolinkurl{CharZeroField} without decidable-equality
assumptions (applicable to $\mathbb C$ and explicitly instantiated for
$\mathbb Q$, $\mathbb Q(\sqrt5)$, and $\mathbb Q(\sqrt5)[i]\subset\mathbb C$ via
\nolinkurl{ComplexQSqrt5}), Gaussian elimination and lower-triangular linear
independence (\nolinkurl{exists_nontrivial_lin_dep},
\nolinkurl{lower_triangular_lin_indep}), the Sch\"utzenberger--Fliess theorem
(\nolinkurl{schutzenberger_fliess}), the padded Zeckendorf bijection
(\nolinkurl{zeckPad_spec}), the $7$-state order and $5$-state immediate
successor pair automata with block-product matrix sums
(\nolinkurl{dfaStrictLt_spec}, \nolinkurl{dfaImmediateSucc_spec},
\nolinkurl{pairSumRep_eval}), Proposition~\ref{prop:equiv}
(\nolinkurl{proposition_2_1}), and the triangular column-difference proof of
Theorems~\ref{thm:main-regular} and~\ref{thm:main-auto}
(\nolinkurl{rowCol_PPL_diag}, \nolinkurl{rowCol_PPL_superdiag},
\nolinkurl{theorem_1_1}, \nolinkurl{theorem_1_2}).
\end{itemize}

\section*{Author Contributions}
\textbf{Georgii Khaziev:} Conceptualization, Methodology, Formal Analysis, Validation. \\\textbf{Timur Kuptsov:} Methodology, Formal Analysis, Validation, Software.

\section*{AI statement}
The original proof was generated by Google Gemini 4 Carbon and subsequently simplified by OpenAI Astra 6.3. All authors carefully reviewed the resulting lean code and verified its correctness. The authors take full responsibility for the final proof and its validity.

\end{document}